\pdfoutput=1
\documentclass[twocolumn,
               showpacs,
               preprintnumbers,
               prl,
               superscriptaddress,
               10pt,
               notitlepage,
               footinbib,
               aps]{revtex4-2}
               
\usepackage{graphicx,amssymb,amsmath,amsthm,amsfonts,epsfig,mathtools}

\usepackage[utf8]{inputenc}
\usepackage{graphicx}
\usepackage{float}
\usepackage{dcolumn}
\usepackage{bm}
\usepackage{color}
\usepackage{soul}
\usepackage[dvipsnames]{xcolor}
\usepackage{hyperref}
\hypersetup{colorlinks=true, citecolor=MidnightBlue,linkcolor=CornflowerBlue, urlcolor=CornflowerBlue, linktocpage=true}
\usepackage{xfrac}
\usepackage{siunitx}
\usepackage{empheq}
\usepackage[normalem]{ulem}

\newcommand{\beqn}{\begin{eqnarray}}
\newcommand{\eeqn}{\end{eqnarray}}
\newcommand{\beq}{\begin{equation}}
\newcommand{\eeq}{\end{equation}}

\newcommand{\citewithfootnote}[2]{%
  \begingroup
  \stepcounter{footnote}%
  \edef\currentfootnotekey{Note\thefootnote}%
  \footnotetext[\value{footnote}]{#2}%
  \expandafter\cite\expandafter{#1,\currentfootnotekey}%
  \endgroup
}

\def\d{\mathrm{d}}

\begin{document}

\title{Vectorization without Pathologies}
\begin{abstract}
We present the first case of neutron star vectorization free of time evolution problems. Vectorization was conceived as an analog of scalarization, where large scalar clouds grow around compact objects due to tachyonic instabilities. However, no-go results established that tachyons entail ill-posed time evolution for vectors, ruling out the idea. We circumvent this via an alternative vectorization mechanism: parametric resonances arising from stellar oscillations. Fully nonlinear computations confirm that vector clouds form around oscillating stars, providing novel tests of gravity.
\end{abstract}

\author{Murat \"Ozinan}
\email{M.Oezinan@campus.lmu.de}
\affiliation{%
Universit\"ats-Sternwarte, Ludwig-Maximilians-Universit\"at M\"unchen, Scheinerstr. 1, 81679 M\"unchen, Germany
}

\author{Fethi M. Ramazano\u{g}lu}
\email{framazanoglu@ku.edu.tr}
\affiliation{Department of Physics, Ko\c{c} University, Rumelifeneri Yolu,
34450 Sar{\i}yer, \.{I}stanbul, T\"{u}rkiye}

\date{\today}
\maketitle

Most ideas to modify general relativity (GR) feature additional degrees of freedom to the metric tensor, with scalar-tensor theories being perhaps the best-known example~\cite{Fujii:2003pa}.  Weak-field constraints have ruled out these theories in large parts of their parameter space~\cite{Will:2014kxa}, but specific ideas rose to prominence by imitating GR closely in most cases, while leading to large deviations under strong gravity. \emph{Spontaneous scalarization,} \emph{scalarization} in short, is arguably the best-known example~\cite{Damour:1992we,Damour:1993hw,Doneva:2022ewd}.

In scalarization, astrophysical objects can be in GR-like configurations or in scalarized ones depending on the properties of the spacetime~\cite{Doneva:2022ewd}. The latter carry large scalar clouds, whose growth is due to tachyonic modes with imaginary effective mass. Such a mode can become unstable due to its imaginary frequency, which drives the solution away from GR until nonlinear terms eventually quench the instability, leading to a stable, scalarized, configuration with potentially large deviations from GR. Originally discovered in neutron stars~\cite{Damour:1993hw}, scalarization was later shown to also occur in black holes~\cite{Doneva:2017bvd,Silva:2017uqg,Antoniou:2017acq} and for generic scalar-tensor theories~\cite{Andreou:2019ikc,Doneva:2022ewd}. Its potential observability with gravitational-wave astronomy has led to a vast literature with many impactful studies~\cite{Sperhake:2017itk,Herdeiro:2018wub, Mendes:2018qwo, Cunha:2019dwb, Herdeiro:2020wei, Berti:2020kgk, Dima:2020yac, Zhang:2021nnn, Silva:2020omi, Kuan:2021lol, East:2021bqk, Lam:2025aur,Unluturk:2025zie, Li:2025mhy}. 
 
One intriguing idea is generalizing scalarization to other field types. The tachyonic instability is not intrinsic to scalar fields, hence a similar coupling in the action was suggested to lead to growth of, for example, vector fields as well~\cite{Ramazanoglu:2017xbl}. This is a natural continuation of applying scalarization to ever more general scalar-tensor theories, the last step going beyond scalars to \emph{tensorization}~\cite{Ramazanoglu:2019gbz,Ramazanoglu:2018hwk,Ramazanoglu:2018tig, Ramazanoglu:2019jrr, Minamitsuji:2020hpl, Oliveira:2020dru, Kase:2020yhw, Minamitsuji:2020pak, Annulli:2019fzq,Barton:2021wfj}. 

However, this line of inquiry was cut short due to the pathological nature of such theories. The tachyonic mechanism of spontaneous scalarization cannot be generalized to other fields due to powerful no-go results. In vectorization, the case studied in most detail, one can show that a tachyonic instability is always accompanied by a ghost, which renders the time evolution ill-posed~\cite{Garcia-Saenz:2021uyv,Silva:2021jya, Demirboga:2021nrc,Doneva:2022ewd,Chiang:2026sow}. This is ultimately connected to a more general pathology where generic coupling terms in vector-tensor theories break the time evolution in an event called loss of hyperbolicity~\cite{Mou:2022hqb,Clough:2022ygm,Coates:2022qia,Coates:2022nif,Coates:2023dmz,Coates:2023swo}. Even though studied in less detail, other field types such as spinors or spin-2 fields seem to behave similarly~\citewithfootnote{Silva:2021jya, Doneva:2022ewd}{\textcite{Minamitsuji:2020hpl} is the only known potential exception to the best of our knowledge.}.

We emphasize that the pathology of vectorization is deadly as far as we know, in the sense that it cannot be resolved by adding more terms to the action as in an ultraviolet (UV) completion. Theories with time evolution problems are not immediately abandoned, since they can be relevant as effective field theories (EFTs), approximate low energy limits of a currently unknown UV-complete theory. Then, pathologies are side effects of the approximation, and the EFT is still worth studying, since it can inform us about the healthy theory that supersedes it. Such a justification is not possible in spontaneous vectorization, because vectorization becomes possible only when the time evolution problems appear. A UV completion that removes the pathology also removes vectorization itself, leaving us with a healthy but relatively uninteresting theory.

We circumvent the above no-go results and present the first example of pathology-free vectorization in the fully nonlinear evolution of an oscillating neutron star. Our underlying mechanism is the parametric resonance of an oscillator instead of a tachyon. The nonminimal coupling in the theory periodically modulates the effective mass of the vector field as the star oscillates, which can drive a stable (real-frequency) mode to large amplitudes when there is parametric resonance. This is unlike a tachyon, which incites growth by imaginary frequencies and is accompanied by the ghost we mentioned. Vector clouds that appear via the new mechanism are not permanent, unlike the tachyonic ones. They eventually decay once the stellar oscillations end, and vectorization is driven rather than spontaneous. However, the resulting configurations can persist for astrophysically relevant timescales and lead to signals similar to those of a stable cloud.

Driving a field via stellar oscillations was previously considered by \textcite{Ikeda:2021pkb}, but specifically for scalar fields. It is one of many interesting ideas in the vast literature on scalarization, whereas it gains a singular prominence in the context of vector-tensor theories, providing the only known path to vectorization to the best of our knowledge. Beyond the resurrection of an old idea, our results open the path for new tests to constrain vector degrees of freedom in modified gravity, similar to what scalarization did for scalar degrees of freedom.

\noindent {\bf \em Resonant amplification of vector fields---}
Our vectorization theory is a direct analog of scalarization obtained by replacing the scalar field with a vector $A_\mu$~\cite{Ramazanoglu:2017xbl}. In units $G=c=1$, the action is
\begin{equation}\label{eq: action}
\begin{aligned}
    S={}{1\over16\pi}\int d^4x\sqrt{-g}\bigl(&R-F_{\mu\nu}F^{\mu\nu}
    -2\mu^2 X\bigr)\\
    &+S_{\rm m}[\Psi_{\rm m};\tilde g_{\mu\nu}].
\end{aligned}
\end{equation}
Here, $F_{\mu\nu}=\nabla_\mu A_\nu-\nabla_\nu A_\mu$, $X\equiv A_\mu A^\mu$, $\tilde g_{\mu\nu}=\mathcal{A}^2(X)g_{\mu\nu}$ and $\Psi_{\rm m}$ represents the matter fields. $\mu>0$ is the bare Proca mass, and we use the common choice $\mathcal{A}(X)=\exp(\beta X/2)$ where $\beta$ is the coupling strength. With these choices, our theory lives on the parameter plane $(\beta,\mu)$.

Variation with respect to $A_\mu$ yields
\begin{equation}\label{eq: eom}
    \nabla_\mu F^{\mu\nu}=M^2 A^\nu,\qquad
    M^2=\mu^2-4\pi\beta\mathcal{A}^4\tilde T,
\end{equation}
where $\tilde T$ is the trace of the matter stress-energy tensor for $\tilde g_{\mu\nu}$. Linearizing about a general relativistic star ($A_\mu=0$) gives $M^2=\mu^2-4\pi\beta \tilde T$. $\tilde T<0$ as long as matter is not strongly relativistic, hence the effective mass squared, $M^2$, can go to  negative values when $\beta<0$, triggering a tachyonic instability. This tachyon can have well-posed time evolution for scalars and is eventually suppressed by nonlinear terms~\cite{Ramazanoglu:2016kul,Doneva:2022ewd}, but it generically leads to time evolution problems for vectors~\cite{Garcia-Saenz:2021uyv,Silva:2021jya}.

An alternative amplification mechanism arises when stellar oscillations periodically modulate the stress-energy, and, in turn, the effective mass squared $M^2$~\cite{Ikeda:2021pkb}. Consider the simplified example of a locally flat region with a spatially uniform, periodically varying effective mass
\begin{equation}\label{eq: oscillating mass}
    M^2(t)=\bar{M}^2
    [1+\eta\cos(\omega t)],
    \qquad |\eta|<1,
\end{equation}
where $\bar{M}$ is the mean effective mass, $\eta$ is the relative modulation amplitude, and $\omega$ is the frequency of the oscillation in our toy model which represents the stellar dynamics. The condition $|\eta|<1$ guarantees $M^2>0$, ensuring that the vector does not feature a tachyon or the ghost that comes with it.

Introducing $s(t)\equiv\ln M^2(t)$, $y=e^{s/2} A_t$ and using the so-called Lorenz condition $\partial_\mu(M^2 A^\mu)=0$~\cite{Silva:2021jya,Coates:2022qia}, we arrive at
\begin{equation} \label{eq: pre-mathieu}
    \ddot y-\nabla^2 y+M_L^2(t)y=0,
    \qquad
    M_L^2=M^2+\ddot s/2
    -\dot s^2/4.
\end{equation}
The longitudinal part of the spatial vector follows from $y$ via the Lorenz condition, having closely related dynamics. Hence the subscript in $M_L$, the effective mass of the longitudinal mode.
 
Expanding $M_L^2$ of Eq.~\eqref{eq: pre-mathieu} to first order in $\eta$ and decomposing $y$ into eigenmodes $y_{L,k}$, for example the overtones of the $\ell=0$ spherical harmonic modes in the radial direction, we arrive at the Mathieu equation~\cite{abramowitz+stegun,bender78:AMM} with frequency $\Omega_k^2=k^2+\bar{M}^2$: 
\begin{equation}\label{eq: mode eqn}
\begin{aligned}
    \ddot y_{L,k}+\left[ \Omega_k^2+ \eta\left(\bar{M}^2-\omega^2/2\right) \cos(\omega t) \right]y_{L,k}=0 .
\end{aligned}
\end{equation}
Moreover, it is also relatively straightforward to show that the transverse modes have a similar formulation, with the change $\left(\bar{M}^2-\omega^2/2 \right) \to \bar{M}^2$ in Eq.~\eqref{eq: mode eqn}.

For our purposes, the essential property of the solutions to Eq.~\eqref{eq: mode eqn} is their instability at the so-called parametric resonances, which occur near $\omega \approx \omega_j \equiv 2\Omega_k/j$, $j=1,2,\dots$ At the center of the principal resonance band $\omega \approx 2\Omega_k$, the longitudinal and transverse instabilities grow at exponential rates of
\begin{equation}\label{eq: growth rate}
    \gamma_L\approx
    \frac{|\eta|}{2\omega}
    \left|\bar{M}^2-\omega^2/2\right|,
    \qquad
    \gamma_T\approx
    \frac{|\eta|\bar{M}^2}{2\omega}.
\end{equation}
Note that this is distinct from a resonance arising from a direct outside forcing term, which grows linearly.

\begin{figure}
    \centering
    \includegraphics[width=\columnwidth]{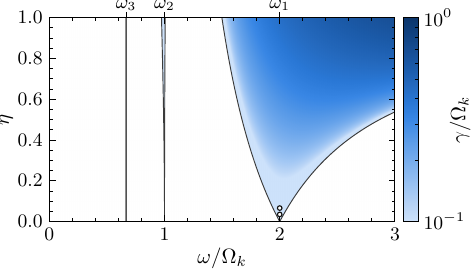}
    \caption{Instability intervals of Eq.~\eqref{eq: mode eqn} on the $(\omega,\eta)$ plane for $j=1,2,3$ and for $\bar M^2=0.12\,\Omega_k^2$ corresponding to Fig.~\ref{fig:amplification}. Colors show the growth rate $\gamma$, white regions having no instability.  The principal interval around $\omega_1$ widens rapidly with $\eta$. The two dots mark the inferred $\eta$ values from the growth rates in Fig.~\ref{fig:amplification}. 
    }
    \label{fig: instability intervals}
\end{figure}
The driving frequency does not have to hit the resonance exactly, rather, exponential growth occurs within an interval around each $\omega_j$, which widens with the oscillation amplitude $\eta$ as in Fig.~\ref{fig: instability intervals}. This means an exact matching of theory and stellar oscillation parameters is not necessary, which we will further discuss below.

Overall, we can have growing vector fields once an oscillating stress-energy tensor causes the effective mass $M^2$ in Eq.~\eqref{eq: eom} to oscillate. Spatial gradients, gravitational redshift, leakage, the finite extent of the star and the higher-order $\eta$ terms alter the simple picture. However, this toy model provides the main idea of the amplification mechanism in our study. We can have more realistic estimates by solving the vector field equations on an approximate oscillating star background as done in \textcite{Ikeda:2021pkb}. However, we will skip such steps and directly continue to the fully nonlinear computation which will explicitly demonstrate vectorization.

Before the nonlinear results, let us discuss the EFT nature of our vectorization. There is no physical limit to $\eta$ in the toy model, and our theory would break down when $|\eta|>1$. However, the breakdown is now separated from the instability that leads to vectorization, which was not possible in the tachyonic mechanism. Parametric resonances can lead to vectorization for $|\eta|<1$ where our theory holds as an EFT, and we can expect an unknown UV completion to address the problems for $|\eta|>1$. We should emphasize that we are not simply ``explaining away'' the problem. Most of our fundamental theories of nature, including GR, are considered to be EFTs in the modern view~\cite{Donoghue:1994dn,Burgess:2003jk,Weinberg:2009bg}. A directly relevant case for us is generic vector-field theories with self-interaction, which are strongly suspected to suffer from loss of hyperbolicity even when vectorization is not in the picture~\cite{Coates:2022qia, Coates:2022nif, Unluturk:2023qgk}, yet they are still commonly studied with the understanding that they are valid below a certain amplitude scale~\cite{Heisenberg:2014rta}.

\noindent {\bf \em  Nonlinear dynamics---}
\label{sec:results_discussion}
We investigate the resonant amplification of vector fields by solving the fully nonlinear, coupled evolution of the vector-tensor-fluid system under spherical symmetry. Our equilibrium neutron star configuration has a gravitational mass of $2.00\,M_\odot$ and areal radius of $11.48\,\mathrm{km}$. We induce stellar oscillations by perturbing the initial radial velocity of the fluid in a manner that reflects a particular oscillation mode, which we picked to be the first radial mode overtone H1 with frequency $\omega_{\rm H1}/2\pi = 6.59 \, \mathrm{kHz}$. We measure the strength of the oscillations in terms of the relative change in the central density of the star, $\delta\rho_c/\rho_c$, which acts as a scaled version of $\eta$ in Eq.~\eqref{eq: oscillating mass}. Details of the initial data and time evolution computations, as well as how vectorization depends on the choice of modes, theory parameters and stellar properties can be found in the \emph{End Matter.}

A parametric resonance depends on both the stellar oscillation frequency and the parameters of the underlying vector-tensor theory, which determine the frequency of the particular Proca mode to be driven, the \emph{trapped mode.} One may equivalently fix either of these and vary the other to investigate the resonances we are interested in. Here, we keep the stellar configuration fixed while finding the appropriate vector theory parameters to place the system near resonance while avoiding the ghost regime. Quantitatively, we define the dimensionless effective mass coefficient
\begin{equation}\label{eq: dimensionless mass}
    \hat z(t,r)\equiv M^2(t,r)/\mu^2
    =1- 4\pi\beta \mathcal{A}^4\tilde T/\mu^2,
\end{equation}
and require that $\hat z(t,r)>0$~\cite{Silva:2021jya}, which we verified to hold at all times in our evolutions. We use $(\beta,\mu) = (-5.357,\,3.067\times10^{-11}\;\mathrm{eV})$, for which $\omega_{\rm H1}$ becomes the principal ($j=1$) resonant frequency of the trapped Proca mode in the pathology-free fashion we described.

The relevant variables for the vector field are the time component $\chi$, the radial component $b$, and the radial electric field $e_A$, all measured by Eulerian observers. We monitor the vector field through $\chi_c\equiv\chi(t,r=0)$ and its energy 
\begin{equation}  \label{eq: energy}
    E_{\rm vec}=\frac{1}{8\pi}\int \sqrt{-g_{tt}}\left[e_A^2+M^2\left(\chi^2+b^2\right)\right]\d V ,
\end{equation} 
which is positive definite as long as $M^2>0$.

\begin{figure}
    \centering
    \includegraphics[width=\columnwidth]{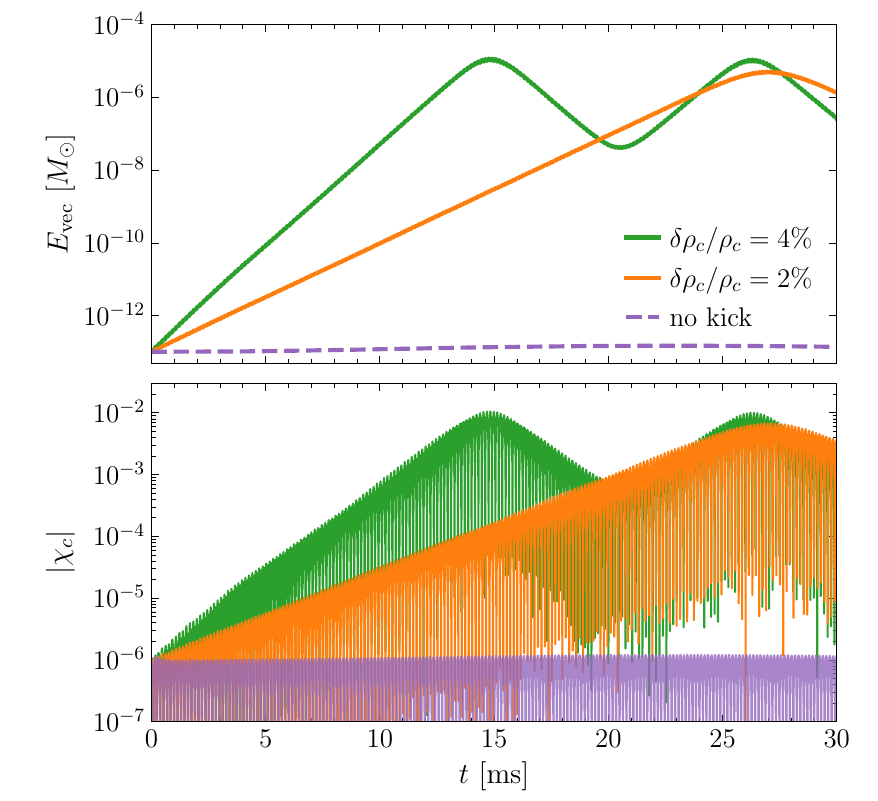}
    \caption{Parametric amplification of the vector field at the principal resonance $\Omega = \omega_{\rm H1}/2$ for different stellar oscillation amplitudes $\delta \rho_c/\rho_c$. Top: The vector-field energy $E_{\rm vec}$~\eqref{eq: energy}. Bottom: The central value of $\chi$, the time component of the vector measured by Eulerian observers. $\delta \rho_c/\rho_c$ strongly determines the growth rate, but significant vectorization is reached at all nonzero amplitudes.}
    \label{fig:amplification}
\end{figure}
\begin{figure}
    \centering
    \includegraphics[width=\columnwidth]{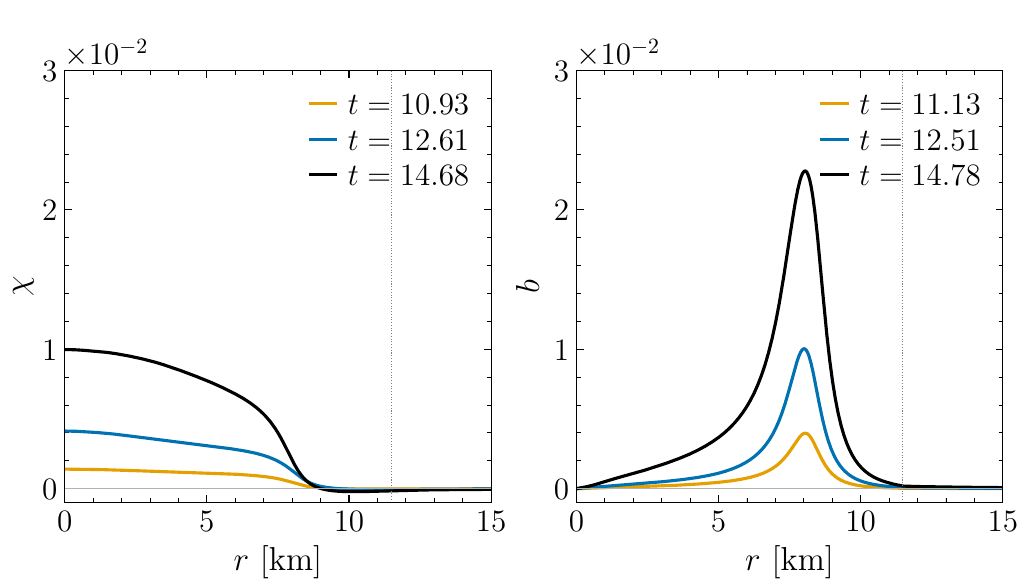}
    \caption{The radial profile of the trapped mode and its growth for $\delta \rho_c/\rho_c=4\%$. For a proper comparison of peak amplitudes, we inverted the curves when needed and considered slightly different times [ms] to account for phase differences. Note that the radial component $b$ dominates $X=A_\mu A^\mu=b^2-\chi^2$ around its maximum. The dotted vertical line marks the stellar surface.}
    \label{fig:profiles}
\end{figure}

Fig.~\ref{fig:amplification} presents vectorization in terms of the initial exponential growth of the field from a tiny seed and the following saturation at relatively large field amplitudes. Fig.~\ref{fig:profiles} shows the same process in terms of the radial profile of the trapped mode.

We consider different stellar oscillation amplitudes $\delta\rho_c/\rho_c = 0\%$, $2\%$, $4\%$ in Fig.~\ref{fig:amplification}. There is no vector field growth for a non-oscillating star, and the initial growth rate has a roughly linear dependence on the stellar oscillation amplitude as expected, since it has the role of $\eta$ in Eq.~\eqref{eq: growth rate}. The vector field amplitude has fast oscillations riding on an envelope, but the envelope and the energy clearly grow and saturate.

The field amplitude at saturation, $\sim 10^{-2}$ in Fig.~\ref{fig:profiles}, is four orders of magnitude larger than the seed value, and is comparable to the scalar field amplitudes encountered in scalarization, even if not the largest cases. Our runs strongly indicate that the saturation energy continues to increase with higher $\delta\rho_c/\rho_c$, but numerical computations also become more challenging in this regime. We also note that, even though it might take longer, milder stellar oscillations can still cause significant vectorization as for $\delta\rho_c/\rho_c=2\%$.

We explained why the field grows in the previous section, but saturation requires understanding the nonlinear effects. For reasons we explain in the \emph{End Matter,} the intrinsic frequency of the trapped mode increases as the mode amplitude grows. This increases the denominator in $\omega/\Omega_k$, which means we move leftwards in Fig.~\ref{fig: instability intervals} from the point we start. The mode is not unstable anymore once we reach the left edge of the instability interval, and the growth stops at what we called saturation. The trapped mode oscillates slowly as it keeps crossing the edge and exchanging energy with the stellar oscillation. In summary, saturation is due to the trapped mode frequency moving too far away from the stellar mode frequency, which is sometimes called \emph{detuning.}

Understanding the prevalence of vectorization, in addition to establishing its existence, is important for astrophysical relevance. Our exact stellar oscillation frequency $\omega_{\rm H1}$ picks a single $\beta$ value for any given $\mu$ on the theory parameter plane $(\beta,\mu)$, but this does not mean vectorization has to be fine tuned. We already saw in Fig.~\ref{fig: instability intervals} that the instability survives in a frequency band that grows wider with $\delta \rho_c/\rho_c$, which in our approach means there will be a strip on the $(\beta,\mu)$ plane that can feature vectorization. We only considered the principal resonant frequency, which gives the dominant contribution, but vectorization can be triggered by other $\omega_j$ as well.

There are further factors that enable vectorization in even larger parts of the vector-tensor theory parameter space. 
First, neutron stars have many relevant oscillation modes, especially when the full three-dimensional dynamics is considered, each enabling vectorization at different patches of $(\beta,\mu)$. Second, each mode is realized in a range rather than at a single value in our universe, since its frequency and that of the trapped mode depend on the mass and rotation rate of the star. Third, it is also possible to excite a pair of vector modes whose frequencies add up to the stellar frequency, which provides further vectorization channels. All these considerations mean that a considerable portion of the vector-tensor theory parameter space is relevant. 

The parameter space of vectorization has not been studied in detail due to the pathologies, but the $(\beta,\mu)$ values we considered here are in the most widely studied range in the case of scalarization of neutron stars~\cite{Doneva:2022ewd}. The deviation from GR, roughly measured by $\mathcal A -1 \approx \beta A_\mu A^\mu/2$, is relatively strong in this case. Moreover, even stronger vectorization is possible by considering more massive stars or other stellar modes.

Lastly, note that our spherically symmetric system can only probe longitudinal modes, but our results are directly relevant for the general three-dimensional case as well. In the $\bar M^2\ll\omega^2$ regime of Eq.~\eqref{eq: growth rate} we are in, $\sfrac{\gamma_L}{\gamma_T} \approx \sfrac{\omega^2}{2\bar M^2} \gg 1$. This means longitudinal modes dominate, and spherically symmetric dynamics can capture the most essential features of vectorization for our choice of stellar oscillations.

\noindent {\bf \em   Discussion---}
We have demonstrated that neutron stars can develop substantial vector-field clouds through parametric amplification, without relying on the tachyonic instability responsible for the pathologies of spontaneous vectorization. The field amplitude $e$-folds within a few milliseconds, suggesting that this mechanism may operate during violent astrophysical events in which neutron stars undergo large-amplitude oscillations. We established the possibility of vectorization, but understanding its details requires further work. In particular, the energy built up in the vector field is expected to be released via vector and gravitational radiation, leading to observable signals, similarly to the case of spontaneous scalarization.

Particularly promising environments are the aftermath of binary neutron-star mergers \cite{Baiotti:2016qnr,Bernuzzi:2020tgt,Sarin:2020gxb}, and close encounters in eccentric compact binaries that excite neutron-star oscillations before the merger~\cite{East:2011xa,Gold:2011df}. Numerical relativity simulations show that newly formed remnants are far from hydrodynamical equilibrium and undergo repeated compression and expansion during the first $\sim 10$--$20\,\mathrm{ms}$ after merger~\cite{Radice:2020ddv}. All stellar oscillation modes can become relevant for vectorization in general three-dimensional dynamics, as we mentioned. For our particular spherically symmetric example the stellar motion can excite quasiradial oscillations, whose nonlinear coupling to nonradial modes produces characteristic features in the post-merger gravitational-wave spectrum~\cite{Stergioulas:2011gd,Bauswein:2015yca,Bernuzzi:2020tgt}. The amplitudes and damping times depend on the equation of state, thermal effects, and dissipative processes. Our $2$--$4\%$ central-density perturbations represent moderate excitations compared to the strongly dynamical behavior of early merger remnants, although their correspondence to individual modes in a rotating remnant remains to be established. 

Investigation of vectorization beyond our current theory in the action~\eqref{eq: action} is also intriguing. Vectorization of black holes that can occur when the field is coupled to curvature terms is an obvious target~\cite{Ramazanoglu:2019gbz}. We suspect the fast damping of black hole quasinormal modes to prevent substantial vectorization, but a thorough understanding requires more detailed studies. We also note that this form of vectorization would be distinct from the growth of minimally coupled massive vector fields due to superradiance~\cite{Brito:2015oca, East:2017ovw}. Vectorization of other objects, such as less compact stars, is also possible in principle, but it might require $\beta$ values that are orders of magnitude larger than unity~\cite{Ramazanoglu:2016kul}. 

We considered the ``canonical'' coupling function $\mathcal{A}(X)=\exp(\beta X/2)$ following the scalarization literature, but this function does not have a particular physical significance. What might occur for other choices is an interesting avenue of research since such choices have recently led to a renewed understanding of scalarization as a phase transition, which revealed previously missed configurations and novel observables~\cite{Unluturk:2025zie,Muniz:2025egq,Ozinan:2026bne, Ozinan:2026ffv,Staykov:2026ojk,Yamak:2026uvw}. Moreover, a detailed analysis of the detuning mechanism responsible for field saturation may reveal coupling forms that allow for even larger field amplitudes and, consequently, distinct and long-lived signals~\cite{Sperhake:2017itk, Kuan:2022oxs, Ozinan:2026ffv, M:2026yut}.

Generalizing our results to other field types is another possibility, now that there is a mechanism that can avoid the ghosts that riddle them similarly to vectors. Totally antisymmetric tensor fields, $p$-forms, are a clear target due to their similarities to vectors~\cite{Ramazanoglu:2019jfy,Unluturk:2024ltf,Ramazanoglu:2026zmc}, spin-half and spin-2 fields being other cases of interest~\cite{Ramazanoglu:2017yun,Ramazanoglu:2018hwk,Minamitsuji:2020hpl}.

The fact that the vector field is concentrated off-center in our examples can have interesting consequences by itself.  This is similar to the recently proposed ``donutization'' in massive scalar-tensor theories, which can substantially modify the \emph{effective} equation of state, allowing hadronic stars to mimic quark-star or hybrid-star mass-radius relations~\cite{Kuan:2026duo}. For the field amplitudes we find, $1-\mathcal{A}\sim 10^{-3}$ and such effects are small, but stronger vectorization could make them relevant.

In \textcite{Ikeda:2021pkb}, a second mechanism to drive growth, termed the \emph{blueshift instability,} was also identified, which arises from repeated reflections of the field at an oscillating stellar surface. This instability predominantly operates in a different frequency regime and was found to be subdominant to parametric resonance for sufficiently strong effective mass modulation. In our simulations, the approximately preserved spatial profile of the growing Proca field suggests that parametric resonance is likewise the dominant amplification mechanism, but the blueshift instability is a future idea to study as yet another channel for vectorization.

\acknowledgments
We acknowledge the use of generative artificial intelligence tools Codex, Claude and Gemini for assistance with code development and debugging, derivation of the details of the toy model and parameter estimation for fully nonlinear computations, as well as for proofreading of the manuscript.

\bibliography{references_all}

@article{Unluturk:2025zie,
    author = {{\"U}nl{\"u}t{\"u}rk, K{\i}van{\c{c}} {\.I}. and Tuna, Semih and Yamak, O{\u{g}}uzhan K. and Ramazano{\u{g}}lu, Fethi M.},
    title = "Nature of Phase Transitions and Metastability in Scalar-Tensor Theories",
    eprint = "2502.01781",
    archivePrefix = "arXiv",
    primaryClass = "gr-qc",
    doi = "10.1103/14xz-d7xf",
    journal = "Phys. Rev. Lett.",
    volume = "135",
    number = "6",
    pages = "061401",
    year = "2025"
}

@article{Muniz:2025egq,
    author = "Muniz, Jo{\~a}o Vitor M. and Ortiz, N{\'e}stor and Mendes, Raissa F. P.",
    title = "Phase transition mechanism of spontaneous scalarization",
    eprint = "2503.11385",
    archivePrefix = "arXiv",
    primaryClass = "gr-qc",
    doi = "10.1103/qh47-qv76",
    journal = "Phys. Rev. D",
    volume = "112",
    number = "6",
    pages = "064037",
    year = "2025"
}

@book{Kreiss73,
  author = {Heinz-Otto Kreiss and Joseph Oliger},
  title = {Methods for the approximate solution of time dependent problems},
  series = {GARP Publications Series},
  number = 10,
  publisher = {World Meteorological Organization and International Council of Scientific Unions},
  address = {Geneva},
  year = 1973
}

@article{Damour:1992we,
      author         = "Damour, Thibault and Esposito-Far{\`e}se, Gilles",
      title          = "{Tensor multiscalar theories of gravitation}",
      journal        = "Class.Quant.Grav.",
      volume         = "9",
      pages          = "2093-2176",
      doi            = "10.1088/0264-9381/9/9/015",
      year           = "1992",
      reportNumber   = "IHES-P-91-93, CPT-91-PE-2542",
      SLACcitation   = "%%CITATION = CQGRD,9,2093;%%",
}

@book{Fujii:2003pa,
      author         = "Fujii, Y. and Maeda, K.",
      title          = "{The Scalar-Tensor Theory of Gravitation}",
      publisher      = "Cambridge University Press",
      address        = "Cambridge",
      year           = "2003",
      ISBN           = "9780511535093"
}

@article{Will:2014kxa,
    author = "Will, Clifford M.",
    title = "{The Confrontation between General Relativity and Experiment}",
    eprint = "1403.7377",
    archivePrefix = "arXiv",
    primaryClass = "gr-qc",
    doi = "10.12942/lrr-2014-4",
    journal = "Living Rev. Rel.",
    volume = "17",
    pages = "4",
    year = "2014"
}

@article{Damour:1993hw,
    author = "Damour, Thibault and Esposito-Far\`ese, Gilles",
    title = "{Nonperturbative strong-field effects in tensor-scalar theories of gravitation}",
    reportNumber = "IHES-P-93-1, CPT-93-PE-2868",
    doi = "10.1103/PhysRevLett.70.2220",
    journal = "Phys. Rev. Lett.",
    volume = "70",
    pages = "2220--2223",
    year = "1993"
}

@article{Brito:2015oca,
      author         = "Brito, Richard and Cardoso, Vitor and Pani, Paolo",
      title          = "{Superradiance}",
      journal        = "Lect. Notes Phys.",
      volume         = "906",
      year           = "2015",
      pages          = "pp.1-237",
      doi            = "10.1007/978-3-319-19000-6",
      eprint         = "1501.06570",
      archivePrefix  = "arXiv",
      primaryClass   = "gr-qc",
      SLACcitation   = "%%CITATION = ARXIV:1501.06570;%%"
}

@article{Ramazanoglu:2016kul,
      author         = "Ramazano\u{g}lu, Fethi M. and Pretorius, Frans",
      title          = "{Spontaneous Scalarization with Massive Fields}",
      journal        = "Phys. Rev.",
      volume         = "D93",
      year           = "2016",
      number         = "6",
      pages          = "064005",
      doi            = "10.1103/PhysRevD.93.064005",
      eprint         = "1601.07475",
      archivePrefix  = "arXiv",
      primaryClass   = "gr-qc",
      SLACcitation   = "%%CITATION = ARXIV:1601.07475;%%"
}

@article{Ramazanoglu:2017yun,
      author         = "Ramazano\u{g}lu, Fethi M",
      title          = "{Regularization of instabilities in gravity theories}",
      journal        = "Phys. Rev.",
      volume         = "D97",
      year           = "2018",
      number         = "2",
      pages          = "024008",
      doi            = "10.1103/PhysRevD.97.024008",
      eprint         = "1710.00863",
      archivePrefix  = "arXiv",
      primaryClass   = "gr-qc",
      SLACcitation   = "%%CITATION = ARXIV:1710.00863;%%"
}

@article{Ramazanoglu:2017xbl,
      author         = "Ramazano\u{g}lu, Fethi M.",
      title          = "{Spontaneous growth of vector fields in gravity}",
      journal        = "Phys. Rev.",
      volume         = "D96",
      year           = "2017",
      number         = "6",
      pages          = "064009",
      doi            = "10.1103/PhysRevD.96.064009",
      eprint         = "1706.01056",
      archivePrefix  = "arXiv",
      primaryClass   = "gr-qc",
      SLACcitation   = "%%CITATION = ARXIV:1706.01056;%%"
}

@article{Ramazanoglu:2018hwk,
      author         = "Ramazano\u{g}lu, Fethi M.",
      title          = "{Spontaneous growth of spinor fields in gravity}",
      journal        = "Phys. Rev.",
      volume         = "D98",
      year           = "2018",
      number         = "4",
      pages          = "044011",
      doi            = "10.1103/PhysRevD.98.044011",
      eprint         = "1804.00594",
      archivePrefix  = "arXiv",
      primaryClass   = "gr-qc",
      SLACcitation   = "%%CITATION = ARXIV:1804.00594;%%"
}

@article{Ramazanoglu:2018tig,
      author         = "Ramazano\u{g}lu, Fethi M.",
      title          = "{Spontaneous growth of gauge fields in gravity through
                        the Higgs mechanism}",
      journal        = "Phys. Rev.",
      volume         = "D98",
      year           = "2018",
      number         = "4",
      pages          = "044013",
      doi            = "10.1103/PhysRevD.98.044013",
      eprint         = "1804.03158",
      archivePrefix  = "arXiv",
      primaryClass   = "gr-qc",
      SLACcitation   = "%%CITATION = ARXIV:1804.03158;%%"
}

@article{Herdeiro:2018wub,
      author         = "Herdeiro, Carlos A. R. and Radu, Eugen and Sanchis-Gual,
                        Nicolas and Font, José A.",
      title          = "{Spontaneous Scalarization of Charged Black Holes}",
      journal        = "Phys. Rev. Lett.",
      volume         = "121",
      year           = "2018",
      number         = "10",
      pages          = "101102",
      doi            = "10.1103/PhysRevLett.121.101102",
      eprint         = "1806.05190",
      archivePrefix  = "arXiv",
      primaryClass   = "gr-qc",
      SLACcitation   = "%%CITATION = ARXIV:1806.05190;%%"
}

@article{Ramazanoglu:2019gbz,
      author         = "Ramazano\u{g}lu, Fethi M.",
      title          = "{Spontaneous tensorization from curvature coupling and
                        beyond}",
      journal        = "Phys. Rev.",
      volume         = "D99",
      year           = "2019",
      number         = "8",
      pages          = "084015",
      doi            = "10.1103/PhysRevD.99.084015",
      eprint         = "1901.10009",
      archivePrefix  = "arXiv",
      primaryClass   = "gr-qc",
      SLACcitation   = "%%CITATION = ARXIV:1901.10009;%%"
}

@article{Antoniou:2017acq,
      author         = "Antoniou, G. and Bakopoulos, A. and Kanti, P.",
      title          = "{Evasion of No-Hair Theorems and Novel Black-Hole
                        Solutions in Gauss-Bonnet Theories}",
      journal        = "Phys. Rev. Lett.",
      volume         = "120",
      year           = "2018",
      number         = "13",
      pages          = "131102",
      doi            = "10.1103/PhysRevLett.120.131102",
      eprint         = "1711.03390",
      archivePrefix  = "arXiv",
      primaryClass   = "hep-th",
      SLACcitation   = "%%CITATION = ARXIV:1711.03390;%%"
}

@article{Doneva:2017bvd,
      author         = "Doneva, Daniela D. and Yazadjiev, Stoytcho S.",
      title          = "{New Gauss-Bonnet Black Holes with Curvature-Induced
                        Scalarization in Extended Scalar-Tensor Theories}",
      journal        = "Phys. Rev. Lett.",
      volume         = "120",
      year           = "2018",
      number         = "13",
      pages          = "131103",
      doi            = "10.1103/PhysRevLett.120.131103",
      eprint         = "1711.01187",
      archivePrefix  = "arXiv",
      primaryClass   = "gr-qc",
      SLACcitation   = "%%CITATION = ARXIV:1711.01187;%%"
}

@article{Silva:2017uqg,
      author         = "Silva, Hector O. and Sakstein, Jeremy and Gualtieri,
                        Leonardo and Sotiriou, Thomas P. and Berti, Emanuele",
      title          = "{Spontaneous scalarization of black holes and compact
                        stars from a Gauss-Bonnet coupling}",
      journal        = "Phys. Rev. Lett.",
      volume         = "120",
      year           = "2018",
      number         = "13",
      pages          = "131104",
      doi            = "10.1103/PhysRevLett.120.131104",
      eprint         = "1711.02080",
      archivePrefix  = "arXiv",
      primaryClass   = "gr-qc",
      SLACcitation   = "%%CITATION = ARXIV:1711.02080;%%"
}

@article{Annulli:2019fzq,
    author = "Annulli, Lorenzo and Cardoso, Vitor and Gualtieri, Leonardo",
    title = "{Electromagnetism and hidden vector fields in modified gravity theories: spontaneous and induced vectorization}",
    eprint = "1901.02461",
    archivePrefix = "arXiv",
    primaryClass = "gr-qc",
    doi = "10.1103/PhysRevD.99.044038",
    journal = "Phys. Rev. D",
    volume = "99",
    number = "4",
    pages = "044038",
    year = "2019"
}

@article{Heisenberg:2014rta,
    author = "Heisenberg, Lavinia",
    title = "{Generalization of the Proca Action}",
    eprint = "1402.7026",
    archivePrefix = "arXiv",
    primaryClass = "hep-th",
    doi = "10.1088/1475-7516/2014/05/015",
    journal = "JCAP",
    volume = "05",
    pages = "015",
    year = "2014"
}

@article{Andreou:2019ikc,
      author         = "Andreou, Nikolas and Franchini, Nicola and Ventagli,
                        Giulia and Sotiriou, Thomas P.",
      title          = "{Spontaneous scalarization in generalized scalar-tensor
                        theory}",
      journal        = "Phys. Rev.",
      volume         = "D99",
      year           = "2019",
      number         = "12",
      pages          = "124022",
      doi            = "10.1103/PhysRevD.99.124022",
      eprint         = "1904.06365",
      archivePrefix  = "arXiv",
      primaryClass   = "gr-qc",
      SLACcitation   = "%%CITATION = ARXIV:1904.06365;%%"
}

@article{Barton:2021wfj,
    author = "Barton, Simon and Hartmann, Betti and Kleihaus, Burkhard and Kunz, Jutta",
    title = "{Spontaneously vectorized Einstein-Gauss-Bonnet black holes}",
    eprint = "2103.01651",
    archivePrefix = "arXiv",
    primaryClass = "gr-qc",
    doi = "10.1016/j.physletb.2021.136336",
    journal = "Phys. Lett. B",
    volume = "817",
    pages = "136336",
    year = "2021"
}

@article{Minamitsuji:2020pak,
    author = "Minamitsuji, Masato",
    title = "{Spontaneous vectorization in the presence of vector field coupling to matter}",
    eprint = "2003.11885",
    archivePrefix = "arXiv",
    primaryClass = "gr-qc",
    doi = "10.1103/PhysRevD.101.104044",
    journal = "Phys. Rev. D",
    volume = "101",
    number = "10",
    pages = "104044",
    year = "2020"
}

@article{Ramazanoglu:2019jfy,
    author = {Ramazano\u{g}lu, Fethi M\"ubin.},
    title = "{Various paths to the spontaneous growth of $p$-form fields}",
    doi = "10.3906/fiz-1908-8",
    journal = "Turk. J. Phys.",
    volume = "43",
    number = "6",
    pages = "586--596",
    year = "2019"
}

@article{Minamitsuji:2020hpl,
    author = "Minamitsuji, Masato",
    title = "{Stealth spontaneous spinorization of relativistic stars}",
    eprint = "2008.12758",
    archivePrefix = "arXiv",
    primaryClass = "gr-qc",
    doi = "10.1103/PhysRevD.102.044048",
    journal = "Phys. Rev. D",
    volume = "102",
    number = "4",
    pages = "044048",
    year = "2020"
}

@article{Ramazanoglu:2019jrr,
    author = {Ramazano\u{g}lu, Fethi M. and \"Unl\"ut\"urk, K\i{}van\c{c} \.I.},
    title = "{Generalized disformal coupling leads to spontaneous tensorization}",
    eprint = "1910.02801",
    archivePrefix = "arXiv",
    primaryClass = "gr-qc",
    doi = "10.1103/PhysRevD.100.084026",
    journal = "Phys. Rev. D",
    volume = "100",
    number = "8",
    pages = "084026",
    year = "2019"
}

@article{Clough:2022ygm,
    author = "Clough, Katy and Helfer, Thomas and Witek, Helvi and Berti, Emanuele",
    title = "{Ghost Instabilities in Self-Interacting Vector Fields: The Problem with Proca Fields}",
    eprint = "2204.10868",
    archivePrefix = "arXiv",
    primaryClass = "gr-qc",
    doi = "10.1103/PhysRevLett.129.151102",
    journal = "Phys. Rev. Lett.",
    volume = "129",
    number = "15",
    pages = "151102",
    year = "2022"
}

@article{Mou:2022hqb,
    author = "Mou, Zong-Gang and Zhang, Hong-Yi",
    title = "{Singularity Problem for Interacting Massive Vectors}",
    eprint = "2204.11324",
    archivePrefix = "arXiv",
    primaryClass = "hep-th",
    doi = "10.1103/PhysRevLett.129.151101",
    journal = "Phys. Rev. Lett.",
    volume = "129",
    number = "15",
    pages = "151101",
    year = "2022"
}

@article{Coates:2022qia,
    author = "Coates, Andrew and Ramazano\u{g}lu, Fethi M.",
    title = "{Intrinsic Pathology of Self-Interacting Vector Fields}",
    eprint = "2205.07784",
    archivePrefix = "arXiv",
    primaryClass = "gr-qc",
    doi = "10.1103/PhysRevLett.129.151103",
    journal = "Phys. Rev. Lett.",
    volume = "129",
    number = "15",
    pages = "151103",
    year = "2022"
}

@article{Garcia-Saenz:2021uyv,
    author = "Garcia-Saenz, Sebastian and Held, Aaron and Zhang, Jun",
    title = "{Destabilization of Black Holes and Stars by Generalized Proca Fields}",
    eprint = "2104.08049",
    archivePrefix = "arXiv",
    primaryClass = "gr-qc",
    reportNumber = "Imperial/TP/2021/SGS/01",
    doi = "10.1103/PhysRevLett.127.131104",
    journal = "Phys. Rev. Lett.",
    volume = "127",
    number = "13",
    pages = "131104",
    year = "2021"
}

@article{Silva:2021jya,
    author = "Silva, Hector O. and Coates, Andrew and Ramazano\u{g}lu, Fethi M. and Sotiriou, Thomas P.",
    title = "{Ghost of vector fields in compact stars}",
    eprint = "2110.04594",
    archivePrefix = "arXiv",
    primaryClass = "gr-qc",
    doi = "10.1103/PhysRevD.105.024046",
    journal = "Phys. Rev. D",
    volume = "105",
    number = "2",
    pages = "024046",
    year = "2022"
}

@article{Demirboga:2021nrc,
    author = "Demirbo\u{g}a, Ekrem S. and Coates, Andrew and Ramazano\u{g}lu, Fethi M.",
    title = "{Instability of vectorized stars}",
    eprint = "2112.04269",
    archivePrefix = "arXiv",
    primaryClass = "gr-qc",
    doi = "10.1103/PhysRevD.105.024057",
    journal = "Phys. Rev. D",
    volume = "105",
    number = "2",
    pages = "024057",
    year = "2022"
}

@article{East:2017ovw,
    author = "East, William E. and Pretorius, Frans",
    title = "{Superradiant Instability and Backreaction of Massive Vector Fields around Kerr Black Holes}",
    eprint = "1704.04791",
    archivePrefix = "arXiv",
    primaryClass = "gr-qc",
    doi = "10.1103/PhysRevLett.119.041101",
    journal = "Phys. Rev. Lett.",
    volume = "119",
    number = "4",
    pages = "041101",
    year = "2017"
}

@article{Coates:2022nif,
    author = "Coates, Andrew and Ramazano\u{g}lu, Fethi M.",
    title = "{Coordinate Singularities of Self-Interacting Vector Field Theories}",
    eprint = "2211.08027",
    archivePrefix = "arXiv",
    primaryClass = "gr-qc",
    doi = "10.1103/PhysRevLett.130.021401",
    journal = "Phys. Rev. Lett.",
    volume = "130",
    number = "2",
    pages = "021401",
    year = "2023"
}

@article{Coates:2023dmz,
    author = "Coates, Andrew and Ramazano\u{g}lu, Fethi M.",
    title = "{Pervasiveness of the breakdown of self-interacting vector field theories}",
    eprint = "2301.02263",
    archivePrefix = "arXiv",
    primaryClass = "gr-qc",
    doi = "10.1103/PhysRevD.107.104036",
    journal = "Phys. Rev. D",
    volume = "107",
    number = "10",
    pages = "104036",
    year = "2023"
}

@article{Doneva:2022ewd,
    author = "Doneva, Daniela D. and Ramazano\u{g}lu, Fethi M. and Silva, Hector O. and Sotiriou, Thomas P. and Yazadjiev, Stoytcho S.",
    title = "{Spontaneous scalarization}",
    eprint = "2211.01766",
    archivePrefix = "arXiv",
    primaryClass = "gr-qc",
    doi = "10.1103/RevModPhys.96.015004",
    journal = "Rev. Mod. Phys.",
    volume = "96",
    number = "1",
    pages = "015004",
    year = "2024"
}

@article{Unluturk:2023qgk,
    author = {\"Unl\"ut\"urk, K\i{}van\c{c} \.I. and Coates, Andrew and Ramazano\u{g}lu, Fethi M.},
    title = "{Loss of hyperbolicity and tachyons in generalized Proca theories}",
    eprint = "2306.03554",
    archivePrefix = "arXiv",
    primaryClass = "gr-qc",
    doi = "10.1103/PhysRevD.108.044022",
    journal = "Phys. Rev. D",
    volume = "108",
    number = "4",
    pages = "044022",
    year = "2023"
}

@article{Coates:2023swo,
    author = "Coates, Andrew and Ramazano\u{g}lu, Fethi M.",
    title = "{Treatments and placebos for the pathologies of effective field theories}",
    eprint = "2307.07743",
    archivePrefix = "arXiv",
    primaryClass = "gr-qc",
    doi = "10.1103/PhysRevD.108.L101501",
    journal = "Phys. Rev. D",
    volume = "108",
    number = "10",
    pages = "L101501",
    year = "2023"
}

@article{Mendes:2018qwo,
    author = "Mendes, Raissa F. P. and Ortiz, N\'estor",
    title = "{New class of quasinormal modes of neutron stars in scalar-tensor gravity}",
    eprint = "1802.07847",
    archivePrefix = "arXiv",
    primaryClass = "gr-qc",
    doi = "10.1103/PhysRevLett.120.201104",
    journal = "Phys. Rev. Lett.",
    volume = "120",
    number = "20",
    pages = "201104",
    year = "2018"
}

@article{Kuan:2022oxs,
    author = "Kuan, Hao-Jui and Suvorov, Arthur G. and Doneva, Daniela D. and Yazadjiev, Stoytcho S.",
    title = "{Gravitational Waves from Accretion-Induced Descalarization in Massive Scalar-Tensor Theory}",
    eprint = "2203.03672",
    archivePrefix = "arXiv",
    primaryClass = "gr-qc",
    reportNumber = "ET-0034A-22",
    doi = "10.1103/PhysRevLett.129.121104",
    journal = "Phys. Rev. Lett.",
    volume = "129",
    number = "12",
    pages = "121104",
    year = "2022"
}

@article{East:2011xa,
    author = "East, William E. and Pretorius, Frans and Stephens, Branson C.",
    title = "{Eccentric black hole-neutron star mergers: effects of black hole spin and equation of state}",
    eprint = "1111.3055",
    archivePrefix = "arXiv",
    primaryClass = "astro-ph.HE",
    doi = "10.1103/PhysRevD.85.124009",
    journal = "Phys. Rev. D",
    volume = "85",
    pages = "124009",
    year = "2012"
}

@article{Ikeda:2021pkb,
    author = "Ikeda, Taishi and Cardoso, Vitor and Zilh\~ao, Miguel",
    title = "{Instabilities of Scalar Fields around Oscillating Stars}",
    eprint = "2110.06937",
    archivePrefix = "arXiv",
    primaryClass = "gr-qc",
    doi = "10.1103/PhysRevLett.127.191101",
    journal = "Phys. Rev. Lett.",
    volume = "127",
    number = "19",
    pages = "191101",
    year = "2021"
}

@article{Sperhake:2017itk,
    author = "Sperhake, Ulrich and Moore, Christopher J. and Rosca, Roxana and Agathos, Michalis and Gerosa, Davide and Ott, Christian D.",
    title = "{Long-lived inverse chirp signals from core collapse in massive scalar-tensor gravity}",
    eprint = "1708.03651",
    archivePrefix = "arXiv",
    primaryClass = "gr-qc",
    doi = "10.1103/PhysRevLett.119.201103",
    journal = "Phys. Rev. Lett.",
    volume = "119",
    number = "20",
    pages = "201103",
    year = "2017"
}

@article{Herdeiro:2020wei,
    author = "Herdeiro, Carlos A. R. and Radu, Eugen and Silva, Hector O. and Sotiriou, Thomas P. and Yunes, Nicol\'as",
    title = "{Spin-induced scalarized black holes}",
    eprint = "2009.03904",
    archivePrefix = "arXiv",
    primaryClass = "gr-qc",
    doi = "10.1103/PhysRevLett.126.011103",
    journal = "Phys. Rev. Lett.",
    volume = "126",
    number = "1",
    pages = "011103",
    year = "2021"
}

@article{Berti:2020kgk,
    author = "Berti, Emanuele and Collodel, Lucas G. and Kleihaus, Burkhard and Kunz, Jutta",
    title = "{Spin-induced black-hole scalarization in Einstein-scalar-Gauss-Bonnet theory}",
    eprint = "2009.03905",
    archivePrefix = "arXiv",
    primaryClass = "gr-qc",
    doi = "10.1103/PhysRevLett.126.011104",
    journal = "Phys. Rev. Lett.",
    volume = "126",
    number = "1",
    pages = "011104",
    year = "2021"
}

@article{Ozinan:2026bne,
    author = {{\"O}zinan, Murat and {\"U}nl{\"u}t{\"u}rk, K{\i}van{\c{c}} {\.I}. and Ramazano{\u{g}}lu, Fethi M.},
    title = "{Underlying mechanisms of phase transitions in scalar-tensor theories}",
    eprint = "2604.24867",
    archivePrefix = "arXiv",
    primaryClass = "gr-qc",
    doi = "10.1103/1brh-qzls",
    journal = "Phys. Rev. D",
    volume = "114",
    number = "2",
    pages = "024054",
    year = "2026"
}

@article{Lam:2025aur,
  title = {Accessing Universal Relations of Binary Neutron Star Waveforms in Massive Scalar-Tensor Theory},
  author = {Lam, Alan Tsz-Lok and Gao, Yong and Kuan, Hao-Jui and Shibata, Masaru and Van Aelst, Karim and Kiuchi, Kenta},
  journal = {Phys. Rev. Lett.},
  volume = {134},
  issue = {15},
  pages = {151402},
  numpages = {8},
  year = {2025},
  month = {Apr},
  publisher = {American Physical Society},
  doi = {10.1103/PhysRevLett.134.151402},
  url = {https://link.aps.org/doi/10.1103/PhysRevLett.134.151402}
}

@misc{Ozinan:2026ffv,
    author = {{\"O}zinan, Murat and Yamak, O{\u{g}}uzhan K. and Ramazano{\u{g}}lu, Fethi M.},
    title = "{Novel Observable Signals from First-Order Gravitational Phase Transitions}",
    eprint = "2608.02736",
    archivePrefix = "arXiv",
    primaryClass = "gr-qc",
    month = "8",
    year = "2026"
}

@article{Einfeldt:1998,
    author = {Einfeldt, Bernd},
    title = {On Godunov-Type Methods for Gas Dynamics},
    journal = {SIAM Journal on Numerical Analysis},
    volume = {25},
    number = {2},
    pages = {294-318},
    year = {1988},
    doi = {10.1137/0725021}
}

@ARTICLE{Colella:1984,
       author = {{Colella}, P. and {Woodward}, Paul R.},
        title = "{The Piecewise Parabolic Method (PPM) for Gas-Dynamical Simulations}",
      journal = {Journal of Computational Physics},
         year = 1984,
        month = sep,
       volume = {54},
        pages = {174-201},
          doi = {10.1016/0021-9991(84)90143-8},
       adsurl = {https://ui.adsabs.harvard.edu/abs/1984JCoPh..54..174C}
}

@ARTICLE{Berger:1984,
       author = {{Berger}, Marsha J. and {Oliger}, Joseph},
        title = "{Adaptive Mesh Refinement for Hyperbolic Partial Differential Equations}",
      journal = {Journal of Computational Physics},
         year = 1984,
        month = mar,
       volume = {53},
       number = {3},
        pages = {484-512},
          doi = {10.1016/0021-9991(84)90073-1},
       adsurl = {https://ui.adsabs.harvard.edu/abs/1984JCoPh..53..484B}
}

@misc{Kuan:2026duo,
    author = "Kuan, Hao-Jui and Lam, Alan Tsz-Lok and Noronha-Hostler, Jacquelyn and Yunes, Nicol{\'a}s",
    title = "{Donutization Inside Neutron Stars: Shell-Localized Scalar Fields}",
    eprint = "2605.26228",
    archivePrefix = "arXiv",
    primaryClass = "gr-qc",
    month = "5",
    year = "2026"
}

@article{Chandrasekhar:1964zz,
    author = "Chandrasekhar, S.",
    title = "{The Dynamical Instability of Gaseous Masses Approaching the Schwarzschild Limit in General Relativity}",
    doi = "10.1086/147938",
    journal = "Astrophys. J.",
    volume = "140",
    pages = "417--433",
    year = "1964",
    note = "[Erratum: Astrophys.J. 140, 1342 (1964)]"
}

@article{Gondek:1997fd,
    author = "Gondek, D. and Haensel, P. and Zdunik, J. L.",
    title = "{Radial pulsations and stability of protoneutron stars}",
    eprint = "astro-ph/9705157",
    archivePrefix = "arXiv",
    journal = "Astron. Astrophys.",
    volume = "325",
    pages = "217--227",
    year = "1997"
}

@article{Cunha:2019dwb,
    author = "Cunha, Pedro V. P. and Herdeiro, Carlos A. R. and Radu, Eugen",
    title = "{Spontaneously Scalarized Kerr Black Holes in Extended Scalar-Tensor{\textendash}Gauss-Bonnet Gravity}",
    eprint = "1904.09997",
    archivePrefix = "arXiv",
    primaryClass = "gr-qc",
    doi = "10.1103/PhysRevLett.123.011101",
    journal = "Phys. Rev. Lett.",
    volume = "123",
    number = "1",
    pages = "011101",
    year = "2019"
}

@article{Silva:2020omi,
    author = "Silva, Hector O. and Witek, Helvi and Elley, Matthew and Yunes, Nicol{\'a}s",
    title = "{Dynamical Descalarization in Binary Black Hole Mergers}",
    eprint = "2012.10436",
    archivePrefix = "arXiv",
    primaryClass = "gr-qc",
    doi = "10.1103/PhysRevLett.127.031101",
    journal = "Phys. Rev. Lett.",
    volume = "127",
    number = "3",
    pages = "031101",
    year = "2021"
}

@article{Li:2025mhy,
    author = "Li, Li and Sun, Ze and Yang, Fu-Guo",
    title = "{Critical Phenomenon inside Asymptotically Flat Black Holes with Spontaneous Scalarization}",
    eprint = "2512.19377",
    archivePrefix = "arXiv",
    primaryClass = "gr-qc",
    doi = "10.1103/l4tf-kqyl",
    journal = "Phys. Rev. Lett.",
    volume = "136",
    number = "25",
    pages = "251402",
    year = "2026"
}

@article{Zhang:2021nnn,
    author = "Zhang, Cheng-Yong and Chen, Qian and Liu, Yunqi and Luo, Wen-Kun and Tian, Yu and Wang, Bin",
    title = "{Critical Phenomena in Dynamical Scalarization of Charged Black Holes}",
    eprint = "2112.07455",
    archivePrefix = "arXiv",
    primaryClass = "gr-qc",
    doi = "10.1103/PhysRevLett.128.161105",
    journal = "Phys. Rev. Lett.",
    volume = "128",
    number = "16",
    pages = "161105",
    year = "2022"
}

@article{Kuan:2021lol,
    author = "Kuan, Hao-Jui and Doneva, Daniela D. and Yazadjiev, Stoytcho S.",
    title = "{Dynamical Formation of Scalarized Black Holes and Neutron Stars through Stellar Core Collapse}",
    eprint = "2103.11999",
    archivePrefix = "arXiv",
    primaryClass = "gr-qc",
    doi = "10.1103/PhysRevLett.127.161103",
    journal = "Phys. Rev. Lett.",
    volume = "127",
    number = "16",
    pages = "161103",
    year = "2021"
}

@article{East:2021bqk,
    author = "East, William E. and Ripley, Justin L.",
    title = "{Dynamics of Spontaneous Black Hole Scalarization and Mergers in Einstein-Scalar-Gauss-Bonnet Gravity}",
    eprint = "2105.08571",
    archivePrefix = "arXiv",
    primaryClass = "gr-qc",
    doi = "10.1103/PhysRevLett.127.101102",
    journal = "Phys. Rev. Lett.",
    volume = "127",
    number = "10",
    pages = "101102",
    year = "2021"
}

@article{Dima:2020yac,
    author = "Dima, Alexandru and Barausse, Enrico and Franchini, Nicola and Sotiriou, Thomas P.",
    title = "{Spin-induced black hole spontaneous scalarization}",
    eprint = "2006.03095",
    archivePrefix = "arXiv",
    primaryClass = "gr-qc",
    doi = "10.1103/PhysRevLett.125.231101",
    journal = "Phys. Rev. Lett.",
    volume = "125",
    number = "23",
    pages = "231101",
    year = "2020"
}

@article{Oliveira:2020dru,
    author = "Oliveira, Jo{\~a}o M. S. and Pombo, Alexandre M.",
    title = "{Spontaneous vectorization of electrically charged black holes}",
    eprint = "2012.07869",
    archivePrefix = "arXiv",
    primaryClass = "gr-qc",
    doi = "10.1103/PhysRevD.103.044004",
    journal = "Phys. Rev. D",
    volume = "103",
    number = "4",
    pages = "044004",
    year = "2021"
}

@article{Kase:2020yhw,
    author = "Kase, Ryotaro and Minamitsuji, Masato and Tsujikawa, Shinji",
    title = "{Neutron stars with a generalized Proca hair and spontaneous vectorization}",
    eprint = "2001.10701",
    archivePrefix = "arXiv",
    primaryClass = "gr-qc",
    doi = "10.1103/PhysRevD.102.024067",
    journal = "Phys. Rev. D",
    volume = "102",
    number = "2",
    pages = "024067",
    year = "2020"
}

@article{Bernuzzi:2020tgt,
    author = "Bernuzzi, Sebastiano",
    title = "{Neutron star merger remnants}",
    eprint = "2004.06419",
    archivePrefix = "arXiv",
    primaryClass = "astro-ph.HE",
    doi = "10.1007/s10714-020-02752-5",
    journal = "Gen. Rel. Grav.",
    volume = "52",
    number = "11",
    pages = "108",
    year = "2020",
    note = "[Erratum: Gen.Rel.Grav. 56, 101 (2024)]"
}

@article{Bauswein:2015yca,
    author = "Bauswein, A. and Stergioulas, N.",
    title = "{Unified picture of the post-merger dynamics and gravitational wave emission in neutron star mergers}",
    eprint = "1502.03176",
    archivePrefix = "arXiv",
    primaryClass = "astro-ph.SR",
    doi = "10.1103/PhysRevD.91.124056",
    journal = "Phys. Rev. D",
    volume = "91",
    number = "12",
    pages = "124056",
    year = "2015"
}

@book{abramowitz+stegun,
  address = {New York},
  author = {Abramowitz, Milton and Stegun, Irene A.},
  description = {BibTeX - Wikipedia, the free encyclopedia},
  edition = {ninth Dover printing, tenth GPO printing},
  publisher = {Dover},
  title = {Handbook of Mathematical Functions with Formulas, Graphs, and Mathematical Tables},
  year = 1964
}

@book{bender78:AMM,
  author = {Bender, C. M. and Orszag, S. A.},
  publisher = {McGraw-Hill},
  title = {{Advanced Mathematical Methods for Scientists and Engineers}},
  year = 1978
}

@article{Gold:2011df,
    author = "Gold, Roman and Bernuzzi, Sebastiano and Thierfelder, Marcus and Brugmann, Bernd and Pretorius, Frans",
    title = "{Eccentric binary neutron star mergers}",
    eprint = "1109.5128",
    archivePrefix = "arXiv",
    primaryClass = "gr-qc",
    doi = "10.1103/PhysRevD.86.121501",
    journal = "Phys. Rev. D",
    volume = "86",
    pages = "121501",
    year = "2012"
}

@article{Radice:2020ddv,
    author = "Radice, David and Bernuzzi, Sebastiano and Perego, Albino",
    title = "{The Dynamics of Binary Neutron Star Mergers and GW170817}",
    eprint = "2002.03863",
    archivePrefix = "arXiv",
    primaryClass = "astro-ph.HE",
    doi = "10.1146/annurev-nucl-013120-114541",
    journal = "Ann. Rev. Nucl. Part. Sci.",
    volume = "70",
    pages = "95--119",
    year = "2020"
}

@article{Unluturk:2024ltf,
    author = {{\"U}nl{\"u}t{\"u}rk, K{\i}van{\c{c}} {\.I}. and Ramazano{\u{g}}lu, Fethi M.},
    title = "{Aspects of time evolution in p-form field theories}",
    eprint = "2406.15321",
    archivePrefix = "arXiv",
    primaryClass = "gr-qc",
    doi = "10.1103/PhysRevD.110.084036",
    journal = "Phys. Rev. D",
    volume = "110",
    number = "8",
    pages = "084036",
    year = "2024"
}

@misc{Yamak:2026uvw,
    author = "Yamak, O{\u{g}}uzhan K. and Staykov, Kalin V. and Ramazano{\u{g}}lu, Fethi M. and Doneva, Daniela D. and Yazadjiev, Stoytcho S.",
    title = "{Missing solutions in scalar-Gauss-Bonnet gravity}",
    eprint = "2611.06246",
    archivePrefix = "arXiv",
    primaryClass = "gr-qc",
    month = "11",
    year = "2026"
}

@article{Ramazanoglu:2026zmc,
    author = {Ramazano{\u{g}}lu, Fethi M. and {\"U}nl{\"u}t{\"u}rk, K{\i}van{\c{c}} {\.I}.},
    title = "{Potentially healthy time evolution in interacting p-form fields}",
    eprint = "2606.23731",
    archivePrefix = "arXiv",
    primaryClass = "gr-qc",
    doi = "10.1088/1742-6596/3264/1/012002",
    journal = "J. Phys. Conf. Ser.",
    volume = "3264",
    number = "1",
    pages = "012002",
    year = "2026"
}

@misc{Chiang:2026sow,
    author = "Chiang, Hsu-Wen and Garcia-Saenz, Sebastian and Sang, Aofei",
    title = "{No-go theorem for spontaneous vectorization}",
    eprint = "2605.13920",
    archivePrefix = "arXiv",
    primaryClass = "gr-qc",
    month = "5",
    year = "2026"
}

@article{Donoghue:1994dn,
    author = "Donoghue, John F.",
    title = "{General relativity as an effective field theory: The leading quantum corrections}",
    eprint = "gr-qc/9405057",
    archivePrefix = "arXiv",
    doi = "10.1103/PhysRevD.50.3874",
    journal = "Phys. Rev. D",
    volume = "50",
    pages = "3874--3888",
    year = "1994"
}

@article{Burgess:2003jk,
    author = "Burgess, C. P.",
    title = "{Quantum gravity in everyday life: General relativity as an effective field theory}",
    eprint = "gr-qc/0311082",
    archivePrefix = "arXiv",
    doi = "10.12942/lrr-2004-5",
    journal = "Living Rev. Rel.",
    volume = "7",
    pages = "5--56",
    year = "2004"
}

@article{Weinberg:2009bg,
    author = "Weinberg, Steven",
    title = "{Effective Field Theory, Past and Future}",
    eprint = "0908.1964",
    archivePrefix = "arXiv",
    primaryClass = "hep-th",
    doi = "10.22323/1.086.0001",
    journal = "PoS",
    volume = "CD09",
    pages = "001",
    year = "2009"
}

@article{Baiotti:2016qnr,
    author = "Baiotti, Luca and Rezzolla, Luciano",
    title = "{Binary neutron star mergers: a review of Einstein's richest laboratory}",
    eprint = "1607.03540",
    archivePrefix = "arXiv",
    primaryClass = "gr-qc",
    doi = "10.1088/1361-6633/aa67bb",
    journal = "Rept. Prog. Phys.",
    volume = "80",
    number = "9",
    pages = "096901",
    year = "2017"
}

@article{Sarin:2020gxb,
    author = "Sarin, Nikhil and Lasky, Paul D.",
    title = "{The evolution of binary neutron star post-merger remnants: a review}",
    eprint = "2012.08172",
    archivePrefix = "arXiv",
    primaryClass = "astro-ph.HE",
    doi = "10.1007/s10714-021-02831-1",
    journal = "Gen. Rel. Grav.",
    volume = "53",
    number = "6",
    pages = "59",
    year = "2021"
}

@article{Stergioulas:2011gd,
    author = "Stergioulas, Nikolaos and Bauswein, Andreas and Zagkouris, Kimon and Janka, Hans-Thomas",
    title = "{Gravitational waves and nonaxisymmetric oscillation modes in mergers of compact object binaries}",
    eprint = "1105.0368",
    archivePrefix = "arXiv",
    primaryClass = "gr-qc",
    doi = "10.1111/j.1365-2966.2011.19493.x",
    journal = "Mon. Not. Roy. Astron. Soc.",
    volume = "418",
    pages = "427",
    year = "2011"
}

@article{Staykov:2026ojk,
    author = "Staykov, Kalin V. and Ramazano{\u{g}}lu, Fethi M. and Doneva, Daniela D. and Yazadjiev, Stoytcho S.",
    title = "{Phase transition structure of scalarized neutron stars: The effect of rotation and linear coupling}",
    eprint = "2604.21298",
    archivePrefix = "arXiv",
    primaryClass = "gr-qc",
    doi = "10.1103/8ht3-r4nb",
    journal = "Phys. Rev. D",
    volume = "114",
    number = "2",
    pages = "024082",
    year = "2026"
}

@misc{M:2026yut,
    author = "M., Jos{\'e} Carlos Olvera and Doneva, Daniela D. and Cerd{\'a}-Dur{\'a}n, Pablo and Font, Jos{\'e} A. and Yazadjiev, Stoytcho S.",
    title = "{Descalarization bursts from Galactic supramassive neutron stars: a kHz continuous-wave target}",
    eprint = "2610.10728",
    archivePrefix = "arXiv",
    primaryClass = "astro-ph.HE",
    month = "10",
    year = "2026"
}

\pagebreak
\hfill\\
\onecolumngrid
\begin{center}
	\textbf{\large End Matter}
\end{center}
\twocolumngrid
\setcounter{equation}{0}
\setcounter{figure}{0}
\setcounter{table}{0}

\renewcommand{\thefigure}{E\arabic{figure}}
\setcounter{figure}{0}

\renewcommand\theequation{E\arabic{equation}}
\renewcommand{\theHequation}{E\arabic{equation}}\renewcommand{\theHfigure}{E\arabic{figure}}

\noindent {\bf \em Oscillating neutron star model---}
Our initial data starts with constructing a static neutron star. Denoting the fluid pressure, rest-mass density, and total energy density in the Jordan frame by $\tilde p, \,\tilde\rho \; \mathrm{and}\; \tilde e$, respectively, we assume a cold polytropic equation of state (EOS) $\tilde p=K \tilde\rho^{\Gamma}$ with $\Gamma=3$ and $K=10^5$ in units $G=c=M_\odot=1$. Although the initial neutron star is cold, we evolve the system using a hybrid EOS containing an additional thermal part with adiabatic index $\Gamma_{\mathrm{th}} = 5/3$. The equilibrium spacetime is described by
\begin{equation}\label{eq: metric}
    ds^2=-e^{\nu(r)}dt^2+e^{\lambda(r)}dr^2+r^2d\Omega^2 .
\end{equation}

We study the dynamics of the vector field in terms of the variables measured by Eulerian observers: the time component $\chi\equiv-n^\mu A_\mu$, the radial component $b\equiv \sqrt{g^{rr}}A_r$ and the radial electric field $e_A\equiv n^\mu F_{\mu\nu}s^\nu$, where $n^\mu=e^{-\nu/2}\delta^\mu_t$ is the four-velocity and $s^\nu=e^{-\lambda/2}\delta^\nu_r$ is the unit radial vector. In these variables $X=b^2-\chi^2$.

After obtaining the equilibrium configuration, we calculate the stellar oscillation modes via linear perturbation theory~\cite{Chandrasekhar:1964zz, Gondek:1997fd, Ikeda:2021pkb}. The lowest spherically symmetric stellar mode is F, and its overtones are named H1, H2, \ldots, with frequencies $\omega_{\rm F}/2\pi = 2.30 \, \mathrm{kHz}$, $\omega_{\rm H1}/2\pi = 6.59 \, \mathrm{kHz}$, $\omega_{\rm H2}/2\pi = 9.94 \, \mathrm{kHz}$. For our nonlinear simulations, we focus on the first radial overtone H1. We explain the reasons for this choice at the end of the section on saturation below.
\begin{figure}
    \centering
    \includegraphics[width=\columnwidth]{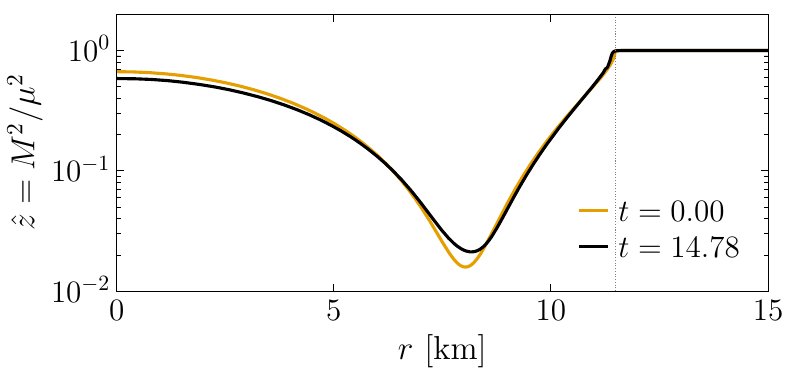}
    \caption{Radial profiles of the normalized effective Proca mass squared in Eq.~\eqref{eq: dimensionless mass}, $\hat z=M^2/\mu^2$, at the initial time (yellow) and at the peak vector-field amplitude (black, $t=14.78\,\mathrm{ms}$), for the $\delta\rho_c/\rho_c=4\%$ run of Fig.~\ref{fig:amplification}. The dotted vertical line marks the stellar surface. }
    \label{fig:zhat_parameters}
\end{figure}

We excite the chosen stellar mode by perturbing the fluid radial velocity while retaining the equilibrium density and pressure profiles in the initial data. We choose sufficiently small stellar oscillation amplitudes to limit mode leakage over the timescales relevant for the resonant amplification.

We find the trapped (longitudinal) Proca mode by linearizing Eq.~\eqref{eq: eom} on the TOV background~\eqref{eq: metric}. Under spherical symmetry, all of $\chi$, $b$ and $e_A$ can be described in terms of the single variable $Q\equiv r^2 e_A = r^2e^{-(\nu+\lambda)/2}\left(\partial_tA_r-\partial_rA_t\right)$ and its derivatives, which, after some algebra, satisfies the Sturm--Liouville problem

\begin{equation}
\frac{d}{dr}\!\left[\frac{e^{(\nu-\lambda)/2}}{r^2M^2}\frac{dQ}{dr}\right]
+\frac{e^{(\lambda-\nu)/2}}{r^2M^2}\left(\Omega^2-e^{\nu}M^2\right)Q=0
\label{eq: sturm liouville}
\end{equation}
with eigenvalue $\Omega^2$. The coefficients are positive only if $M^2>0$, which is guaranteed by $\hat z>0$. We require regularity at the center, $Q\propto r^3$, and exponential decay outside the star, $Q\propto e^{-\kappa r}$ with $\kappa=\sqrt{\mu^2-\Omega^2}$. The mode is therefore trapped only if $\Omega<\mu$. We solve the above problem with a shooting method. The Proca field is initialized as this trapped mode with a small amplitude, $\sim 10^{-6}$. 

Finally, we need to ensure that $\omega_{\rm H1} = 2\Omega$ (choosing the principal interval $j=1$), so that the parametric resonance occurs. This is only possible when the vector-tensor theory parameters $(\beta,\mu)$ satisfy a certain relationship. Note that $\omega_{\rm H1}$ does not depend on the theory parameters, it is fixed once we construct our equilibrium star. The frequency of the trapped mode depends on the stellar structure as well as the theory parameters, which means we have a root finding problem. We want the $(\beta,\mu)$ values that satisfy $\Omega(\beta,\mu)-\omega_{\rm H1}/2=0$, since the stellar structure is already fixed.

The above task is greatly simplified by the fact that $\Omega$ is essentially determined by a single number, the minimum value of $\hat{z}=M^2/\mu^2$ in Eq.~\eqref{eq: dimensionless mass}, $\hat z_{\min}$, when $\hat z_{\min} \ll 1$, which is our case of interest. This is because Eq.~\eqref{eq: sturm liouville} is dominated by the inverse powers of $M$, which attain large values within a small region around $\hat z_{\min}$ where $\hat{z}^{-1} \gg 1$.
We then simply find the value of $\hat z_{\min}$ where the resonance condition is satisfied, $\omega_{\rm H1} = 2\Omega(\hat z_{\rm res})$, which is $\hat z_{\rm res}=1.59\times10^{-2}$ for our example in Fig.~\ref{fig:amplification}. $\hat z_{\rm res}$ is a compound variable, but it directly implies a relationship between the theory parameters if resonance is to occur: 
\begin{equation}\label{eq: beta mu}
\begin{aligned}
  \beta_{\rm res}&=-\frac{\mu^2 \left(1-\hat z_{\rm res}\right) }{4\pi|\tilde T|_{\max}}
  \approx -0.579\, (1-\hat z_{\rm res})\left(\frac{\mu}{10^{-11}\,\mathrm{eV}}\right)^{2}.
\end{aligned}
\end{equation}
Hence, our resonance is satisfied by a curve given by Eq.~\eqref{eq: beta mu}, not a single point, on the theory parameter plane. The curve starts at $\mu=\omega_{\rm H1}/2\simeq1.36\times10^{-11}\,\mathrm{eV}$ in this case, below which the mode is not trapped.

\noindent {\bf \em Mechanism of saturation and the strength of vectorization---}
The detuning we identified as the mechanism of saturation depends on the idea that the growing vector field increases the frequency of the trapped mode. To see this, we first establish that $\Omega \sim \hat{z}_{\min}^{1/4}$ when $\hat{z}_{\min} \ll 1$ by multiplying Eq.~\eqref{eq: sturm liouville} by $Q$, integrating over the whole space, and isolating the dominant contribution around $\hat{z} =\hat{z}_{\min}$. Hence, $\Omega$ is an increasing function of $\hat{z}_{\min}$ in this regime. Since the spacelike components of $A_\mu$ dominate around the minimum of $\hat z$ (Fig.~\ref{fig:profiles}), a growing trapped mode lowers $\mathcal A^4=e^{2\beta X}$ for our negative $\beta$. This, in turn, increases $\hat{z}_{\min}$ as in Fig.~\ref{fig:zhat_parameters}, hence also $\Omega$. 

Understanding the saturation mechanism also helps estimate how strongly a star can vectorize depending on theory parameters and stellar properties. Let us start with slightly changing the $(\beta,\mu)$ values for the same oscillating star, which in turn changes $\hat{z}_{\min}$. This means we do not start right at the resonant frequency, but a bit to the right or left in the principal instability interval of Fig.~\ref{fig: instability intervals}. Recall that vectorization always moves us leftward in this figure, eventually making us exit the instability interval, where the growth ends and saturation occurs. Then, if we start from a more rightward point at a given $\eta$, we stay in the interval for longer. This leads to more growth before saturation, hence higher saturation energies. We confirmed this with numerical evolutions. When $\omega_{\rm H1}/\Omega\simeq2.05$ ($\hat z_{\min}=1.44\times10^{-2}$), saturation occurs at a vector energy about $1.5$ times larger than for the theory at the center of the resonance (the case in Fig.~\ref{fig:amplification}).

As for the dependence of saturation amplitude on the stellar parameters, more massive stars correspond to larger $\hat z_{\rm res}$, which delays detuning and typically leads to higher saturation amplitudes. Hence, vectorization and the resulting deviations from GR can be expected to be even larger than in Fig.~\ref{fig:amplification} in such cases as hypermassive neutron stars after mergers. In the other direction, vectorization is still relatively strong for less massive stars, for example a $1.8\,M_\odot$ star has saturation vector field amplitudes that are $\sim 2$--$3$ times lower.

The stellar oscillation modes are also important in determining the saturation amplitude, hence the strength of vectorization. One needs much smaller $\hat z_{\min}$ values to bring the fundamental mode F into resonance in the case of Fig.~\ref{fig:amplification}, which leads to earlier saturation. The vector field grows at comparable rates to H1, but it saturates at an amplitude more than an order of magnitude lower. However, this does not mean that the F mode is irrelevant, since it can attain vectorization comparable to Fig.~\ref{fig:amplification} if other factors such as stellar mass or EOS are different.

\begin{figure}
    \centering
    \includegraphics[width=\columnwidth]{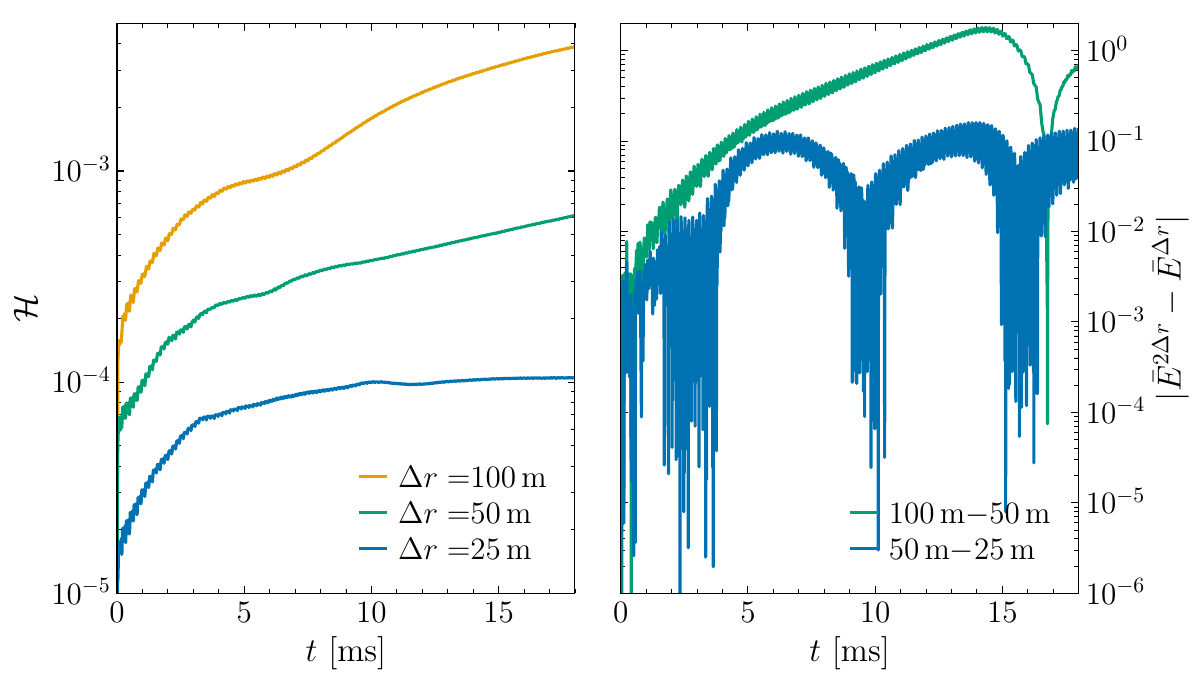}
    \caption{Convergence of the numerics for the $\delta\rho_c/\rho_c=4\%$ run in Fig.~\ref{fig:amplification}, through the growth and saturation (peak at $t\simeq15\,$ms) of the vector field. Left: $L_2$ norm of the Hamiltonian-constraint violation $\mathcal{H}$, the difference between the metric function obtained from the Hamiltonian constraint and its freely evolved counterpart. Right: Truncation-error estimate of the energy in the vector field, $E_{\rm vec}$, via the difference of $\bar E\equiv\ln\left(E_{\rm vec}/E_{\rm vec}(t=0)\right)$ between successive grid spacings $|\bar E^{2\Delta r}-\bar E^{\Delta r}|$. See the text for some caveats.}
    \label{fig:convergence}
\end{figure}
%
\noindent {\bf \em Numerical evolution---}
We evolve the Einstein--Proca--hydrodynamics system under spherical symmetry by a method of lines approach in polar areal coordinates. The hydrodynamics equations are expressed in a conservative form, wherein baryon number and the total energy and momentum (including Proca contributions) are evolved. For the hydrodynamics, we use a high-resolution shock-capturing scheme with piecewise-parabolic (PPM) reconstruction~\cite{Colella:1984} and the Harten--Lax--van Leer--Einfeldt (HLLE) approximate Riemann solver~\cite{Einfeldt:1998}. Discretization of the Proca equations is done by centered finite differences with Kreiss--Oliger dissipation~\cite{Kreiss73}. Time evolution of the system is performed using a strong stability preserving third-order Runge--Kutta (SSP-RK3) algorithm. At each intermediate stage, we recover the spacetime metric by solving the radial Einstein constraints, along with the independent evolution of the radial metric function as a check for consistency and convergence. The fluid primitives and the temporal component of the Proca field are recovered through a nonlinear process involving the solution of the Gauss constraint.

We use fixed mesh refinement with four nested levels centered at the origin, each refined by a factor of two over the next coarser one and covered by $768$ cells, with Berger--Oliger time subcycling~\cite{Berger:1984} and refluxing at level boundaries. The levels extend to $r=13$, $26$, $52$ and $104\,M_\odot$ ($19$, $38$, $77$ and $154\,$km), so that the whole star lies on the finest level, with $\Delta r=25\,$m, while the coarsest level has $\Delta r=200\,$m. The outer boundary is at $r_{\max}=104\,M_\odot\simeq154\,$km, where we impose outgoing boundary conditions. 

The convergence of the gravity and vector sectors for $\Delta r=100$, $50$ and $25\,$m is shown in Fig.~\ref{fig:convergence}. On finer grids ($\Delta r=12.5$ and $6.25\,$m), effects that coarser grids damp, such as higher stellar modes and the shocks at the stellar surface, show up increasingly. They shift the dynamics in time and add to $\mathcal{H}$ near the surface, so that we do not see clear convergence at a fixed time. Nevertheless, the essential aspects of vectorization are robust. From $\Delta r=25$ to $6.25\,$m the growth rate per unit amplitude of the stellar oscillation changes by less than $3\%$, the first maximum of $E_{\rm vec}$ is reached at $t=14.8$--$15.0\,$ms and its value increases by about $7\%$ per halving of $\Delta r$.


\end{document}